\documentclass[aps,prd,showpacs,onecolumn,nofootinbib,superscriptaddress]{revtex4-2}
\usepackage{amsmath,amssymb,amsfonts}
\usepackage{bm}
\usepackage{verbatim}
\usepackage{hyperref}
\usepackage{braket}
\usepackage{color}
\usepackage{graphicx,graphics}
\usepackage[title,titletoc]{appendix}

\newcommand{\cP}{\mathcal{P}}

\newcommand{\al}{\alpha}

\begin{document}

\title{Extreme deviations of energy transfer in the Kipnis-Marchioro-Presutti model} 

\author{Ruslan A.~Abramchuk}
\email{ruslan.abramchuk@mail.huji.ac.il}
\affiliation{Racah Institute of Physics, Hebrew University of
Jerusalem, Jerusalem 91904, Israel}
\author{Naftali R. Smith}
\email{naftalismith@gmail.com}
\affiliation{Racah Institute of Physics, Hebrew University of
Jerusalem, Jerusalem 91904, Israel}
\author{Baruch Meerson}
\email{meerson@mail.huji.ac.il}
\affiliation{Racah Institute of Physics, Hebrew University of
Jerusalem, Jerusalem 91904, Israel}

\date{\today}

\begin{abstract}
We study extreme deviations of nonstationary energy transfer in the one-dimensional Kipnis–Marchioro–Presutti (KMP) model. 
We assume that the process starts from a localized energy distribution, and the observable is the energy transferred by time $T$ {(measured in microscopic units)} beyond a very large distance $X\gg T\gg  1$.
In this regime fluctuating hydrodynamics  and macroscopic fluctuation theory  break down because of discrete lattice effects. 
Using an exact duality property of the discrete KMP model, 
    we map the transferred energy moments onto complete-transfer probabilities for interacting dual particles.  
A moment-based change of measure (tilting) then separates the overall propagation cost from its dependence on the transferred energy, 
    and the tilted measure admits a large deviation principle. 
The tilted large-deviation function is proportional to $X$, 
    while the associated tilted rate function obeys a recently proposed gamma universality. 
Removing the tilt one obtains the desired extreme asymptotic of the transferred energy distribution. We also argue for the ensemble of trajectories dominating this asymptotic.
\end{abstract}

\maketitle
\section{Introduction}
\label{SectIntro}

Large deviation theory \cite{Cramer1938,LargeDevRev2009,majumdar2017,VaradhanBook,OonoRev,DemboBook,HollanderBook} 
provides a systematic method of analysis of rare events and their statistics in a broad class of Markov processes. In their turn,
diffusive lattice gases  \cite{SpohnBook,LigettBook,KipnisBook} is a versatile family of models for investigating how inter-particle interactions in extended mass- or energy-conserving systems determine macroscopic transport and its fluctuations, including large deviations. Different inter-particle interactions,  such as exclusion, inclusion, energy exchange etc. may lead to the same mean-field dynamics as independent random walks, but exhibit very different large-deviation statistics of macroscopic observables.

A powerful approach to large-deviation statistics of lattice gases is the macroscopic fluctuation theory (MFT) \cite{MFToriginalpapers}, which
combines  the Martin–Siggia–Rose–Janssen–de Dominicis (MSRJD) path-integral formalism of fluctuational hydrodynamics (FHD) \cite{MSR73,Janssen1976,dominicis_1976} with the Freidlin–Wentzell's weak-noise theory \cite{freidlin1998random}. 
The MFT boils down to a saddle-point evaluation of the path integral with effective  hydrodynamic  action (the coarse-grained action). The microscopic information is encoded by two transport coefficients provided by the FHD: the diffusivity $D(\rho)$ and the mobility $\sigma(\rho)$, where $\rho$ is the coarse-grained density. 
The MFT has proven remarkably successful in determining a broad range of large-deviation statistics far from equilibrium, see Refs. \cite{Derrida2007,MFTReview,Jonarecent} for reviews. 

Unsurprisingly, a theory based on a small parameter breaks down when the parameter ceases to be small. A crucial demand of the FHD of lattice gases -- with its assumed local thermodynamic equilibrium --  is scale separation. At the level of MFT this translates to the demand that the action of the process, conditioned on the specified large deviation, be dominated by length scales much larger than the underlying lattice spacing. When the large-deviation constraint pushes the system into an extreme regime where this scale separation is violated, FHD and the MFT break down, and one must resort to the underlying microscopic lattice gas model. 

Here, we illustrate this general situation by analyzing extremely large deviations of time-dependent energy transfer in the celebrated Kipnis-Marchioro-Presutti (KMP) model \cite{TheKMP}, which is a particular member of the KMP family of lattice gases \cite{KMPmmeq}.
In the KMP model there are immobile ``agents" occupying the whole lattice and carrying continuous amounts of energy.  At each random move (the time between the moves is exponentially distributed) the total energy of two randomly chosen nearest neighbors is redistributed among them according to uniform distribution. We will assume that all the system's energy $W$ is initially localized on a single site $i=0$ and evaluate the probability distribution function (PDF) that, by a given time $T$, a finite fraction $J/W$ of this energy, where $0\leq J/W<1$, is transferred beyond a large distance $X$.  Within the MFT formalism this problem was exactly solved, by Inverse Scattering Method, in Ref. \cite{KMPdeltaX} (see also Ref. \cite{KrajenbrinkPRE} where a mathematically equivalent problem  was solved in a different context).  Up to a pre-exponential factor $O(1)$, the resulting large-$X$ asymptotic of the probability distribution is approximately given by
\begin{equation}
-\ln P_{\text{MFT}}(J,T,X) \simeq X\ln \left(\frac{X^2}{e^2 T\ln \frac{W}{J}}\right).
\label{BSMresult}
\end{equation}
For this MFT result to apply, it is necessary that the fundamental length scale of this setting -- the diffusion length $\sqrt{T}$ -- is much larger than the lattice spacing (we set the diffusivity and the lattice spacing to be $1$). A necessary condition for the scale separation therefore is $\sqrt{T}\gg 1$.  However, the external large parameter $X\gg 1$ introduces an additional condition. Indeed,  when the parameter $X/\sqrt{T}$ is large,   the optimal path dominating large deviations of $J$
involves a traveling doublon: two adjacent localized solitary pulses, one in the energy density and the other in the gradient
of the conjugate field \cite{Meerson2013}. Since the characteristic width of the doublon scales as $T/X$, the scale separation demands a strong inequality $T\gg X$. Overall, the asymptotic behavior (\ref{BSMresult}), obtained using the MFT, holds if
\begin{equation}\label{doubleinequalityMFT}
1\ll \sqrt{T}\ll X \ll T,
\end{equation}
that is $T$ must be the largest parameter of the problem.  Here we consider an alternative regime
\begin{equation}\label{doubleinequality}
1\ll T\ll X ,
\end{equation}
where the discreteness of the KMP model -- and the ensuing lack of local thermodynamic equilibrium -- play a crucial role. 

In the absence of powerful MFT machinery, one needs another formalism for dealing with large deviations.  Here we employ a remarkable dual  representation, specific to the KMP process \cite{Carinci2013}, in combination with a standard method of large deviation theory \cite{LargeDevRev2009}: exponential change of measure (tilting). 

The dual KMP process -- a system of interacting random walkers on an infinite 1D lattice -- was introduced already in the original KMP paper \cite{TheKMP} and used there as the primary calculation tool\footnote{A general group-theory based description of dualities in families of systems linked to algebraic representations  can be found in Ref. \cite{DualityBook}.}. 
In its turn, a properly tilted measure makes the extreme transfer typical and the associated scaled cumulant generating function (SCGF) well-defined, 
    while for the original PDF the CGF can be degenerate. 

As we observe here, the tilting allows one to separate the `kinematic' dependence -- the dependence on $X$ and $T$ -- of the PDF, 
    so that the tilted rate function is a function of the transferred energy only.
The tilted distribution turns out  to be the gamma distribution, see Eq. \eqref{EqIb}  below. The gamma distribution describes a universal behavior of sums of a large number of continuous non-negative independent identically distributed random variables (i.i.d's).  Thus we discover that the extreme deviations of the energy transfer obey the recently proposed gamma universality \cite{GammaExtremeDev} (see also Appendix \ref{AppGamma}), providing an important insight into the  microscopic trajectories saturating the PDF of extreme transfer.  The obtained PDF of the transferred energy, Eq. \eqref{EqPmuFT}, bears a striking resemblance to the corresponding large-$X$  MFT asymptotic \cite{KMPdeltaX}, except that it exceeds it by a very large factor $2^X$.

The remainder of the paper is organized as follows: 
in Section \ref{SectDefs} we formulate the model, formulate the extreme transfer problem and provide a lower bound of the corresponding PDF. In Section \ref{SectLDP} we construct a LDP for a tilted PDF \eqref{EqIb} of the extreme transfer, and obtain our main  result \eqref{EqPmuFT}. Section \ref{SectConc} includes a brief discussion. 
Some technical details of calculations are deferred to the Appendices. 

\section{Large deviation principle for extreme energy transfer}

\subsection{KMP model and a lower bound}\label{SectDefs}

We start with the microscopic master equation for the KMP model \cite{TheKMP}.
The KMP dynamics is generated by random uniform redistribution of `energy' 
    in continuous time with rate \(r\)
    between any pair of adjacent sites on the infinite 1D lattice.
The energy at a site $k$  at a given moment in time is described by a non-negative real value \(U_k(t)\ge 0\). 
The master equation describes a Markov time evolution of the multivariate PDF \(\cP(\{U\},t)\):
\begin{align}
    \partial_t\cP(\{U\},t) &= r\sum_k\Big(\int_0^1d\al ~\cP(\{\ldots,U_{k-1},
         \al(U_k+U_{k+1}),(1-\al)(U_k+U_{k+1}),U_{k+2}\ldots\},t)
         - \cP(\{U\},t)\Big).   \label{EqKMP}
\end{align}
The equation states that, at any moment of time, 
    the energy content \(U_k+U_{k+1}\) of any two neighboring sites $k$ and $k+1$,
    gets redistributed  between the sites, with the rate $r$, according to the uniform distribution.
This conserves the total energy. In the rest of the paper we fix the rate $r=2$ along with the unit lattice spacing $\delta_x=1$ so that the diffusion coefficient $D=(1/2)r\delta_x^2=1$ \cite{TheKMP}. The lattice site index $X$ is then equal to the distance to this site from the site $k=0$. We assume that all the energy is initially concentrated at the origin, and other sites are empty:
\begin{gather}
U_k(0)=W\delta_{k,0},
\end{gather}
where $\delta_{k,0}$ is the Kronecker delta. We focus on the statistics of transferred energy, previously studied within MFT in Ref. \cite{KMPdeltaX}. 
Our macroscopic observable -- the transferred energy --
    is defined as the total amount of energy to the right of a given site $X>0$ 
    at the observation time $T$.
Since all the sites except $k=0$ are initially empty,
    this total amount of energy equals the energy transferred through the left boundary of the region:
\begin{gather}
    \hat J = \sum_{k\ge X}U_k(T). \label{EqJTX}
\end{gather}
The energy conservation  restricts the transferred energy values to \(0\le J\le W\).
The transferred energy PDF
    is expressed straightforwardly 
\begin{gather}
    \cP(J,T,X)=\braket{\delta(\hat J-J)}
\end{gather}
where the averaging is over the random process \eqref{EqKMP}. As explained in Sec. \ref{SectIntro}, we focus on the regime 
$1\ll T\ll X$, where transfer of a significant
amount of energy, $J=O(W)$, represents an extremely large deviation which invalidates the MFT results  \cite{KMPdeltaX}. 

Let us first present a lower bound for $\cP(J,T,X)$, which is saturated by a certain ensemble of extreme microscopic trajectories, 
    each of which is admitted by the KMP generator \eqref{EqKMP}.
We assume that, for such an extreme trajectory, the process develops in the minimum possible number of steps, which is exactly $X\gg1$, and at every step almost all energy is transferred to the right.

The probability factor that describes the subsequent activation of links in the right order in a relatively short time $T\ll X$,
    is given by the position probability of a random walker with the hopping rate $r=2$:
\begin{gather}
    \cP_\text{RW}(X,T) = e^{-4T}I_{X}(4T), \label{EqPRW}
\end{gather}
see, e.g. Ref. \cite{KrapivskyBook}. Here $I_X(4T)$ is the modified Bessel function. 

At every step, almost all of the energy is redistributed  to the right.
After $X$ steps the transferred energy must be
\begin{gather}
    J = W\prod_{k=1}^X \al_k, 
\end{gather}
where the energy redistribution shares $\al_k\in [0,1]$ are sampled from the uniform distribution $p_U(\al)=1$, as defined by the KMP generator.
Then the logarithm of the transferred energy,
\begin{gather}
    h=\ln \frac WJ,  \label{Eqhdef}
\end{gather}
is a sum of i.i.d's $\xi_k= -\ln\al_k$,
\begin{gather}
    h = \sum_{k=1}^X \xi_k,
\end{gather}
which obey the exponential distribution \(p(\xi)=e^{-\xi},~\xi\ge 0\), as follows from the probability invariance
\(p(\xi) |d\xi| = p_U(\al(\xi)) |d\al(\xi)|\).
Then, following the example considered in Appendix \ref{AppExample} ($N$ corresponds to $X$, and $\Xi$ corresponds to $h/X$),
we obtain the probability factor which describes these energy transfers:
\begin{gather}
    P_J 
        \simeq \left(\frac eX \ln\frac WJ\right)^X, ~X\gg1, ~J\sim W.
\end{gather}
The resulting lower bound on the transferred energy PDF, which we denote by $P$ (to distinguish it from $\cP$), reads 
\begin{equation}
    P (J,T,X) = P_J ~\cP_\text{RW}(X,T)\,.
\label{Pexact}
\end{equation}
Using this equation alongside the $X\gg T$ asymptotics \cite{NIST} of  $I_X(4T)$ in Eq.~\eqref{EqPRW},
    we arrive at the lower bound of the PDF:
\begin{gather}
-\ln P(J,T,X) = X\ln\frac{X^2}{2 e^2 T\ln\frac WJ} +o(X). \label{EqSest}
\end{gather}
{We will see below that, remarkably, this bound matches} our final leading-order result for the probability,  Eq.~\eqref{EqPmuFT}. We will discuss one important consequence of this coincidence later. Here we note that, somewhat surprisingly, the first term in Eq.~(\ref{EqSest}) almost coincides 
with the MFT result of Ref. \cite{KMPdeltaX}, see Eq. \eqref{BSMresult}. 
We also observe that, since $X\gg T$, the $J$-independent 
{factors in the expression in Eq.~(\ref{EqSest}) -- which can be called a kinematic contribution -- strongly suppress} the probability of energy transfer.

\subsection{Tilted measure and LDP}\label{SectLDP}

Having found a lower bound for the probability, Eq.~(\ref{EqSest}), we now aim at determining the probability itself with a controlled precision.  To construct a meaningful large deviation principle, we choose the large parameter $X$ as the LDP speed and apply tilting, that is an exponential change of measure. For a detailed exposition of this technique see Appendix C.2 of Ref. \cite{LargeDevRev2009}. The general idea of the measure change is to deform a PDF in a way that a rare event becomes a typical one. As we will see shortly, for the tilted measure a well-defined SCGF indeed exists.

The rescaled variable \eqref{Eqhdef} is assumed to be finite in the extreme transfer regime. 
Since \(e^{-mh} = (J/W)^m\), the \emph{exponential family} for $h$ is naturally indexed by the order $m$ of the transferred energy moment,
\begin{gather}
    \cP_m(h) 
        = \frac{e^{-mh}\cP(J(h),X,T)}{\braket{e^{-m h}}},
\end{gather}
where we have omitted the arguments $X$ and $T$ on the left hand side.
We disregard the Jacobian $|dJ/dh|=J$ since it would yield a subleading contribution.

As will be seen in the following, the kinematic suppression of energy transfer, which is manifest in the  bound \eqref{EqSest}, can be eliminated, and the extreme transferred energy values can be made typical, by fixing the measure change index \(m=X\gg 1\). 
Let us introduce the tilted  measure $\cP_b(h)$ (the subscript `b' is for `biased') as follows:
\begin{gather}
    \cP_b(h) 
        = \frac{(J/W)^{X}\cP(J,X,T)}{\braket{(\hat J/W)^{X}}}.
        \label{EqPb}
\end{gather}
Once the transferred energy moments are known, the SCGF $\mu_b(\xi)$  immediately follows:
\begin{gather}
    \mu_b(\xi) = \lim_{X\to+\infty}X^{-1}\ln\braket{e^{\xi X h}}_b
        = \lim_{X\to+\infty}X^{-1}\ln\frac{\braket{(\hat J/W)^{X(1-\xi)}}}{\braket{(\hat J/W)^{X}}} \label{EqMub}.
\end{gather}
To calculate the moments we employ a remarkable duality of the KMP model,
    which was introduced already in the original paper \cite{TheKMP}.
The duality establishes equality of dynamic averages of a duality function,
    averaged over the original degrees of freedom $U_k$, 
    as well as over dual degrees of freedom $n_k$ \cite{TheKMP,Carinci2013}. 
For duality between the KMP model and a certain model of interacting RWs,
    which we will further call the dual KMP and introduce shortly,
    the duality function is defined as
\begin{gather}
    F[U,n] = \prod_{k\in\text{lat}}\frac{U_k^{n_k}}{n_k!}.
\end{gather}
For a given configuration $n_k(0)$ and the evolution of $U_k(t)$, governed by the KMP master equation \eqref{EqKMP}, 
    the average of the duality function at any moment in time is exactly equal to 
    its dual average
\begin{gather}
    \braket{F[U(t),n(0)]}_U \equiv \braket{F[U(0),n(t)]}_n^\text{dual},
\end{gather}
where the dual process $n_k(t)$ is governed by the dual KMP master equation
\begin{gather}
    \partial_t\tilde\cP(\{n\}, t) = \sum_k\frac{2}{n_k+n_{k+1}+1}
        \sum_{q=0}^{n_k+n_{k+1}}\left(\tilde\cP(\{\ldots,n_{k-1},q,n_k+n_{k+1}-q,n_{k+2}\ldots\},t)-\tilde\cP(\{n\},t)\right).
\end{gather}
This master equation describes the population dynamics of \emph{interacting} RWs 
    ($n_k(t)=0,1,2,\ldots$ is the number of the dual particles at a lattice site $k$ at time $t$).
The jumps are allowed only between neighboring sites.
The jump rate of the dual RWs is proportional to the original process rate $r$ (which we set to be $2$),
    but also depends on the population sizes of the neighboring sites.  

With the identity 
$$
(x_1+x_2+\ldots+x_N)^m = \sum_{\{n_k\ge 0| \sum n_k=m\}}\frac{m!}{n_1!\ldots n_N!}x_1^{n_1}\ldots x_N^{n_N}, 
$$
the transferred energy moments can be expressed in terms of the duality function:
\begin{gather}
    \frac{\hat J^m}{m!} = \sum_{\{n_k\}}F[U_k(T),n_k],
        \text{ where } \{n_k\}=\{n_k|\sum_{k\ge X}n_k=m,~n_{k<X}=0\}.
\end{gather}
Applying the duality (see Appendix \ref{SectDual} for a detailed derivation),  we find that the $m$-th transferred energy moment can be expressed via the dual process \emph{probability} that all $m$ dual particles move from the localized initial condition to the right of the site $X$ by time $T$:
\begin{gather}
    \braket{\hat J^m} = W^m\tilde \cP_m(T,X),\quad
        \tilde \cP_m(T,X)=\tilde\cP\Big(\{n_k|\sum_{k\ge X} n_k=m, n_{k<X}=0\},T
        \Big|\{m\delta_{k,0}\}, 0\Big).
\end{gather}

We argue that the extreme transfer regime of the original KMP is saturated by 
the one-cluster sector of the dual KMP process,
in which all $m$ dual particles occupy the same site at any moment in time.
It follows from the dual KMP master equation that the one-cluster motion is described by a decaying random walker probability,
with the effective jump rate $2/(m+1)$.  An analysis of corrections to the one-cluster baseline, performed in Appendix \ref{SectDual}, shows that the one-cluster sector indeed dominates because, in the $X\gg T$ limit,
the minimization of the number of steps maximizes the probability.
The moments then read
\begin{gather}
    \frac{\braket{\hat J^m}}{W^m} \simeq e^{-2T}I_{X}\left(\frac{4T}{m+1}\right).
    \label{EqJm}
\end{gather}

Now we can calculate the SCGF \eqref{EqMub}. Using the $\nu\gg 1$ asymptotics of the modified Bessel function \cite{NIST}, 
$$
I_\nu(z)\simeq\frac{1}{\sqrt{2\pi \nu}}\left(\frac{ez}{2\nu}\right)^\nu,
$$
we arrive at a remarkably simple result
\begin{gather}
    \mu_b(\xi) = -\ln(1-\xi), 
\end{gather}
where $\xi<1$. As one can see,  the kinematic factor 
\(X\ln\frac{X^2}{2 e T}\) was entirely absorbed by the tilt.

\begin{figure}[h!]
\centering
\begin{minipage}{0.45\textwidth}
    \includegraphics[width=.95\textwidth]{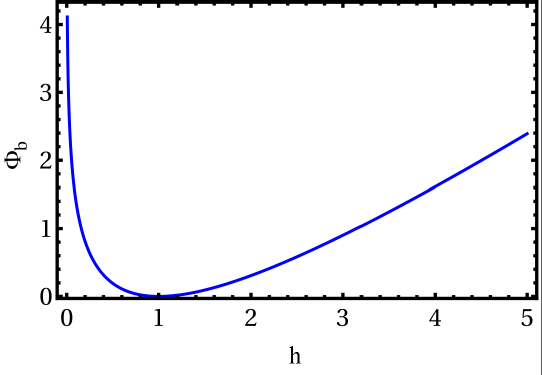}
    \caption{The tilted rate function \eqref{EqIb} which generates the gamma distribution.
    \label{FigIb}}
\end{minipage}
\end{figure}

Applying the Legendre-Fenchel transform \cite{LargeDevRev2009}, we obtain the tilted rate function \(\Phi_b(h)\),
    which controls the asymptotic accuracy of the tilted distribution
    \(\cP_b(h) \asymp e^{-X\Phi_b(h)}\) at \(~X\to\infty\):
\begin{gather}
    \Phi_b(h) 
        = h-1-\ln h, \quad h = \mu_b'(\xi) = \frac{1}{1-\xi}.
    \label{EqIb}
\end{gather}
For the tilted distribution, finite values of transferred energy became typical, see the minimum position at Fig.~\ref{FigIb}, regardless of the kinematic suppression. We also observe (see also Appendix \ref{AppGamma}) that the large-deviation principle for the extreme transfer we have just obtained obeys the recently proposed gamma-universality  for large deviations \cite{GammaExtremeDev}.  

Expressing the original distribution via the tilted distribution using \eqref{EqPb}, 
    we obtain the extreme tail of the transferred energy statistics we are after:
\begin{align}
    -\ln\cP(J,T,X) &\simeq 
        X\ln\frac{X^2}{2 e^2 T\ln\frac WJ}.  
        \label{EqPmuFT}
\end{align}
We also observe that $- \ln \cP$ depends on the transferred energy $J$ very weakly, compared to its leading-order dependence on $X$ and $T$.

\begin{figure}[h!]
\centering
\begin{minipage}{0.45\textwidth}
    \includegraphics[width=.95\textwidth]{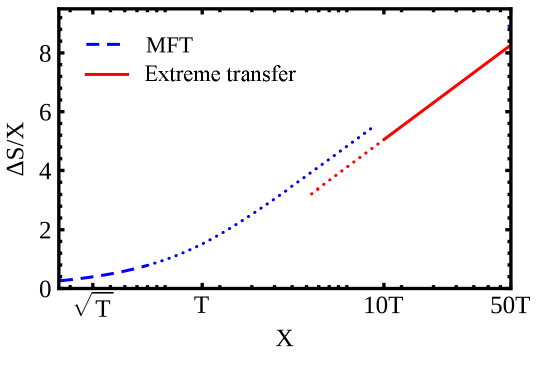}
    \caption{Shown is the $X$-dependent part of the action \(\Delta S(X) = S(J,X,T)-S(J,0,T)\) where \(~S\simeq-\ln\cP\), as a function of $X$ for $J=W/2$ and $T=16$. The LDP result \eqref{EqPmuFT} (solid line) is applicable at large $X$.}
    \label{FigDS}
    \vspace{3\baselineskip}
\end{minipage}
\end{figure}

The large-$X$ asymptotic~(\ref{EqPmuFT}) is the main technical result of this work. Remarkably, it coincides with 
the lower bound (\ref{EqSest}).  We also note that this result is strikingly similar -- up to the factor of 2 under the external logarithm -- to the large-$X$ MFT asymptotic~(\ref{BSMresult}), obtained in Ref. \cite{KMPdeltaX}.
Still, because of this factor-of-2 difference, the two results for {$-\ln \cP(J,T,X)$} differ by a very large term $X\ln2 \gg 1$. As a result, the
extreme energy transfer as described by \eqref{EqPmuFT} is more probable than the MFT would formally predict beyond its validity domain {by a very large factor $2^X$}.
Further, the validity domains of the two results do not overlap. This is because the extreme deviations, as described by Eq.~(\ref{EqPmuFT}), assume $X \gg 1$ but $T/X\ll 1$, while the MFT asymptotic, Eq.~(\ref{BSMresult}) assumes  $\sqrt T \ll X\ll T$.
See Fig.~\ref{FigDS} for a numerical comparison,  where both dependencies are formally continued to the intermediate region $X\sim T$.

Which microscopic trajectories of the process, in terms of the original energy variables of the KMP model, dominate the PDF (\ref{EqPmuFT})? 
The  coincidence of the lower bound \eqref{EqSest} with the true leading-order PDF \eqref{EqPmuFT} strongly suggests that the dominating trajectories are those extreme trajectories that we postulated when calculating the bound. 

\section{Discussion}\label{SectConc}

We have studied extreme deviations of nonstationary energy transfer in the KMP model in the regime $1\ll T\ll X$,
    where the MFT optimal path -- a doublon of width $\sim T/X$ -- would be narrower than the lattice spacing,
    so that FHD and MFT break down.
Using the exact duality of the KMP model, we expressed the moments of the transferred energy through
    the probability that a cluster of $m$ dual particles travels beyond $X$, Eq.~\eqref{EqJm}.
Tilting the measure with $m=X$ absorbs the kinematic cost $X\ln[X^2/(2eT)]$ of covering the distance $X$ in time $T$,
    and the tilted rate function \eqref{EqIb} takes the gamma form.
The resulting asymptotic \eqref{EqPmuFT} coincides with the lower bound \eqref{EqSest},
    which is built from a ``relay'' of $X$ consecutive bond activations,
    each passing a uniformly distributed share $\al_k$ of the energy one site to the right.
The link between the two calculations is explicit:
    the one-cluster hop factor $1/(m+1)$ in Eq.~\eqref{EqJm} is the $m$-th moment of a single redistribution share,
\begin{equation}
    \frac{1}{m+1}=\int_0^1\al^m d\al=\braket{\al^m},\qquad
    \left(\frac{1}{m+1}\right)^X=\Big\langle\prod_{k=1}^X\al_k^m\Big\rangle .
    \label{EqHopMoment}
\end{equation}
The gamma distribution \eqref{EqIb} therefore describes the statistics of the optimal sequences of energy transfers,
    in line with the general statement of Ref.~\cite{GammaExtremeDev}.
Formally continued to $T\ll X$, the MFT asymptotic \eqref{BSMresult} underestimates the probability by the large factor $2^X$.

The two ingredients of our result -- the kinematic cost of $X$ ordered events and the gamma statistics of the product of the shares --
    suggest a straightforward extension to generalized KMP models,
    in which the share $\al$ is drawn from the Beta distribution
    $p_s(\al)=[\al(1-\al)]^{s-1}/B(s,s)$, $s>0$,
    see e.g. Ref.~\cite{KMPmmeq}; the KMP model corresponds to $s=1$.
Near $\xi\to0^+$, the density of $\xi=-\ln\al$ behaves as $p(\xi)\simeq\xi^{s-1}/B(s,s)$,
    which is the form assumed in Appendix~\ref{AppGamma}, with the exponent $s$ and $c=1/B(s,s)$.
The lower-bound construction of Sec.~\ref{SectDefs}, combined with Eq.~\eqref{EqThGamma}, then yields
\begin{equation}
    -\ln\cP(J,T,X)\simeq X\ln\frac{X}{2eT}+sX\ln\frac{sX}{e\ln\frac WJ}-X\ln\frac{\Gamma(2s)}{\Gamma(s)} ,
    \label{EqBetaKMP}
\end{equation}
which reduces to Eq.~\eqref{EqPmuFT} at $s=1$.
The tilted distribution is again a gamma distribution, now with the shape parameter $sX$.
The dual side gives the same exponent:
    the one-cluster hop factor \eqref{EqHopMoment} becomes
    $\braket{\al^m}=B(s+m,s)/B(s,s)\simeq [\Gamma(2s)/\Gamma(s)]\,m^{-s}$ at $m\gg1$,
    and removing the tilt reproduces Eq.~\eqref{EqBetaKMP}.

A useful reference case is provided by $N$ independent continuous-time RWs
    with the hopping rate $1$ to each neighbor (so that $D=1$), all starting at the origin \cite{KrapivskyBook,Burov2020}.
Here the solution is exact for arbitrary $T$ and $X$:
    the number $n$ of walkers found at $k\ge X$ at time $T$ is binomially distributed,
\begin{equation}
    \cP(n)=\binom{N}{n}p^n(1-p)^{N-n},\qquad
    p(X,T)=\sum_{k\ge X}e^{-2T}I_k(2T).
    \label{EqRWbinom}
\end{equation}
Note that $p(X,T)$ coincides with the first moment $\braket{\hat J}/W$ of the KMP model:
    for $m=1$ the dual process is a single RW.
Using the uniform large-order asymptotics of $I_X$ \cite{NIST}, one obtains at $X,T\gg1$
\begin{equation}
    -\ln p \simeq 2T-\sqrt{X^2+4T^2}+X\,\text{arcsinh}\frac{X}{2T}
    \simeq
    \begin{cases}
        X^2/(4T), & X\ll T,\\[2pt]
        X\ln\left[X/(eT)\right], & X\gg T,
    \end{cases}
    \label{EqRWcrossover}
\end{equation}
and, for fixed $N$ and $n$, $-\ln\cP(n)\simeq -n\ln p$.
For non-interacting particles, therefore, a single explicit function describes the crossover
    from the diffusive (hydrodynamic) regime $X\ll T$ to the lattice-dominated regime $X\gg T$,
    where each transferred particle costs $X\ln[X/(eT)]$, the price of $X$ ordered jumps.
In the KMP model a single relay of $X$ bond activations transfers a macroscopic amount of energy,
    and the kinematic term $X\ln[X/(2eT)]$ in Eqs.~\eqref{EqSest} and \eqref{EqPmuFT} has the same origin.
There is, however, an important difference.
For the KMP model, the MFT asymptotic \eqref{BSMresult} captures the leading $X\ln X$ structure
    and misses only a numerical factor under the logarithm.
For the RWs, the hydrodynamic result $X^2/(4T)$, continued to $X\gg T$, has a different functional form altogether.

Similar breakdowns of MFT in an extreme transport regime occur in other exactly solvable lattice gases. An example is provided by the tracer statistics in the SSEP with a step initial condition \cite{mallick2018,mallick2024},
    which is closely related to the statistics of the transferred mass.
For instance, consider the degenerate step, where all sites to the left of the origin are initially occupied
    and all sites to the right are empty, and the probability that the tracer initially at site $-X$
    reaches the origin by time $T$. At large $X$, the corresponding rate function calculated using MFT \cite{mallick2024}
    behaves as $\sim X^3/T$, whereas the exact microscopic solution \cite{mallick2018} gives $\sim X^2\ln(X/T)$.
As in the case of the RWs, and in contrast to the KMP model, here the MFT misses even the power of $X$.
The difference stems from the elementary moves:
    in the KMP model a single bond activation can transfer a macroscopic amount of energy,
    whereas in particle models each jump transfers a single particle.
    
The next challenge would be to explore the crossover regime $X=O(T)$, where neither MFT nor our extreme-deviation calculations apply. An even greater challenge is to develop a general framework for extreme deviations in arbitrary lattice gases.

\section{Acknowledgments}

We thank Eldad Bettelheim for a useful discussion at an initial stage of this project. 
Our research is supported by the Israel Science Foundation (Grants
Nos.~1579/25 and 2651/23) and by the Binational Science Foundation through
Grant No.~2024162. NRS acknowledges support from the Golda Meir Fellowship. 
The authors acknowledge the use of generative AI,  in particular ChatGPT (OpenAI), 
in the preparation of this manuscript. The authors retain full responsibility for the content.

\appendix

\section{The gamma distribution universality}\label{AppGamma}

In the recent paper \cite{GammaExtremeDev} the Pad\'e approximation was utilized to extend the logic of the central limit theorem to the zero value of sums of non-negative continuous i.i.d's.
In contrast to the Taylor series terms, each Pad\'e approximant retains information about non-local properties of the approximated function. 
Thus the Pad\'e approximation allows to hard-code the information about the i.i.d.~variable support in the analytic structure,
    while retaining only the two leading moments as numerical input. 
The approach relies on an assumption of fundamental validity of the Pad\'e approximation,
    which was suggested long time ago \cite{BakerPade}. 
In this Appendix we consider properties of sums of non-negative continuous i.i.d's near zero
    with mild assumptions and make limited universality claims.
As explained at the end of Section \ref{SectLDP}, the gamma distribution emerged in our problem exactly in that way,
    where the non-negative i.i.d's are the minus logarithms of redistribution shares. 

For a large number $N\to+\infty$ of non-negative continuous i.i.d's $\xi_m\ge0$,
    with a power-law behavior of the distribution $p(\xi)$ near zero,
    and a finite non-zero mean $\braket{\xi_m}=\bar\xi>0$
\begin{gather}
    p(\xi)\simeq c\xi^{\al-1},~\xi\to+0; \quad \al>0,~c>0,
\end{gather}
the distribution of the normalized sum of the i.i.d's 
\begin{gather}
    \Xi_N = \frac{1}{N\bar\xi}\sum_{m=1}^N\xi_m, \label{EqPN}
    \quad P_N(\Xi) = \braket{\delta(\Xi-\Xi_N)}
\end{gather}
behaves at zero as the gamma distribution
\begin{gather}
    P_N(\Xi) \simeq \Xi^{\al N} e^{N\big(\al-\al\ln(\al/\bar\xi)+\ln(c\Gamma(\al))\big)},
    \quad \Xi\to0^+. \label{EqThGamma}
\end{gather}
In the vicinity of its mean $\braket{\Xi}=1$, assuming a finite variance of $\xi_i$, 
    the Central Limit Theorem surely applies.

The statement \eqref{EqThGamma} can be proven briefly using the Cramer's theorem \cite{LargeDevRev2009}
\begin{gather}
    Z(\lambda) = \int_0^{+\infty}d\xi ~p(\xi)e^{-\lambda\xi}
        \sim c\Gamma(\al)\lambda^{-\al}, ~\lambda\to+\infty, \\
    P_N(\Xi)\asymp e^{-NI(\Xi)}, \quad 
        I(\Xi) = \sup_{\lambda>0}(-\lambda\bar\xi\Xi-\ln Z(\lambda)),
\end{gather}
which leads to \eqref{EqThGamma}.

The tilt-normalized sum 
\begin{gather}
    \tilde\Xi_N=\frac{1}{N\bar\xi_\lambda}\sum_{m=1}^N\xi_m,
\end{gather} 
    where \(\bar\xi_\lambda=-\partial_\lambda\ln Z(\lambda)\),
    in the limit $\lambda\to+\infty$ 
    obeys the gamma distribution universally:
\begin{gather}
    \tilde P_N(\tilde\Xi)\asymp e^{-N\al(\tilde\Xi-1-\ln\tilde\Xi)}
\end{gather}
However, this result does not provide any additional information.
This form conceals the awkward dependence \eqref{EqThGamma} on $\bar\xi$ and $c$.

\subsection{A simple example}\label{AppExample}

The normalized sum \eqref{EqPN} of a large number $N\to+\infty$ of exponentially distributed i.i.d's $\xi_m$ with the mean $\bar\xi$,
\begin{gather}
    p(\xi_m) = \bar\xi^{-1}e^{-\xi_m/\bar\xi},
\end{gather}
is the gamma distribution,
\begin{gather}
    P_N(\Xi) \simeq \sqrt{\frac{N}{2\pi }}\Xi^{-1} e^{-N(\Xi-1-\ln\Xi)}.
\end{gather}
The Central Limit Theorem applies in the vicinity of the mean $\Xi\sim\braket{\Xi}=1$ with
    \(P_N(\Xi)\simeq\sqrt{\frac{N}{2\pi}}e^{-N(\Xi-1)^2/2}\),
    while at $\Xi\to+0$ the PDF is algebraic 
    $P_N(\Xi)\sim e^N\Xi^{N-1}$,
    in accordance with \eqref{EqThGamma} with $\al=1,~c=\bar\xi^{-1}$.

\section{Energy moments from the duality}\label{SectDual}

With the dual KMP process \cite{TheKMP} for non-negative integers on the lattice \(n_k(t)\), 
the problem of calculation of a transferred energy moment for KMP can be mapped onto a large deviation problem for interacting random walkers. Some of the equations of this section appeared in the main text,
    but we present them again for convenience. 

The core of the duality is the equivalence between dynamical averages of a duality function expressed in terms of the original degrees of freedom $U_k$ and those expressed in terms of the dual degrees of freedom $n_k$ \cite{TheKMP}.
The duality function between the KMP model and an interacting RWs model, which we call the dual KMP,
is defined as follows:
\begin{gather}
    F[U,n] = \prod_{k\in\text{lattice}}\frac{U_k^{n_k}}{n_k!}.
\end{gather}
For a given configuration $n_k(0)$ and the evolution of $U_k(t)$, governed by the KMP master equation \eqref{EqKMP}, 
    the average of the duality function at any moment in time  is exactly equal to 
    its dual average
\begin{gather}
    \braket{F[U(t),n(0)]}_U \equiv \braket{F[U(0),n(t)]}_n^\text{dual},
    \label{EqDuality}
\end{gather}
where the dual process $n_k(t)$ is governed by the dual KMP master equation
\begin{gather}
    \partial_t\tilde\cP(\{n\}, t) = \sum_k\frac{2}{n_k+n_{k+1}+1}
        \sum_{q=0}^{n_k+n_{k+1}}\left[\tilde\cP(\{\ldots,n_{k-1},q,n_k+n_{k+1}-q,n_{k+2}\ldots\},t)-\tilde\cP(\{n\},t)\right]
        \label{EqKMPdual}
\end{gather}
Similar dualities are also known for other lattice gases, see Refs. \cite{Carinci2013,DualityBook} and references therein for a list of examples.

Using the identity 
$$
(x_1+x_2+\ldots+x_N)^m = \sum_{\{n_k\ge 0| \sum n_k=m\}}\frac{m!}{n_1!\ldots n_N!}x_1^{n_1}\ldots x_N^{n_N},
$$
we can express the transferred energy moments via the duality function \cite{Carinci2013}:
\begin{gather}
    \frac{\hat J^m}{m!} = \sum_{\{n_k\}}F[U_k(T),n_k],\quad
        \text{ where } \{n_k\}=\{n_k|\sum_{k\ge X}n_k=m,~n_{k<X}=0\} \label{EqJmdual}
\end{gather}
is a restricted support set (\(k\ge X\)). For the full support set the quantity
$$
    m!\sum_{\{n_k|\sum_kn_k=m\}}F[U,n]= W^m 
$$
is conserved and defined by the conservation of $U$-field.
With the localized initial conditions for $U$, 
\begin{gather}
    \frac{W^m}{m!} = F[W\delta_{k,0}, \tilde n_k], \label{EqFdelta}
\end{gather}
the only $n$-configuration which produces a non-zero contribution is the localized one
\begin{gather}
    \tilde n_k = m\delta_{k,0}.\label{EqFdelta1}
\end{gather}

Then, using Eqs.~\eqref{EqJmdual} and \eqref{EqDuality} and assuming the localized initial condition for $U$,  we can express the $m$-th moment of the transferred energy $J$ in terms of the dual KMP dynamics:
\begin{gather}
    \frac{\braket{\hat J^m}}{m!}
        = \sum_{\{n_k|\sum_{k\ge X}n_k=m,n_{k<X}=0\}}
        \braket{F[W\delta_{k,0},n(T)]}^\text{dual}_{n(0)=n}.
\end{gather}
The averaging is a summation over all micro-configurations weighted with the PDF:
\begin{gather}
    \braket{F[W\delta_{k,0},n(T)]}^\text{dual}_{n(0)=n}
    = \sum_{\{n'\}}\tilde \cP\Big(\{n'\}, T\Big|n, 0\Big)F[W\delta_{k,0},n'],
\end{gather}
where the sum simplifies with \eqref{EqFdelta}, \eqref{EqFdelta1}.

Since the dual KMP generator is time-reversible (the probability of each elementary step depends on the total number of particles at the sites involved, which is preserved by the step), the boundary conditions can be swapped.
Finally, the $m$-th transferred energy moment of the initial problem can be expressed, for any integer $m>0$, 
via the dual process probability 
that all $m$ dual particles move from the localized initial condition to the right of site $X$ by time $T$:
\begin{gather}
    \braket{\hat J^m} = W^m\tilde \cP_m(T,X),\quad
        \tilde \cP_m(T,X)=\tilde\cP\Big(\{n_k|\sum_{k\ge X} n_k=m, n_{k<X}=0\},T
        \Big|\{m\delta_{k,0}\}, 0\Big).
\end{gather}

As argued in the main text, the extreme transfer regime of the original KMP is saturated by the one-cluster sector of the dual KMP process, in which all $m$ dual particles move together. We denote this one-cluster propagation probability as \(\tilde\cP^{(1)}_m(T,X)\). From the dual KMP master equation \eqref{EqKMPdual} it immediately follows that
the one cluster probability is equal to a random walker probability with the effective rate \(\frac{r}{m+1}\)
multiplied by a time-exponential decaying factor, which represents the probability that the cluster does not fall apart
    \cite{KrapivskyBook}:
\begin{gather}
    \tilde\cP^{(1)}_m(T,X)=  
        e^{-4T\frac{m-1}{m+1}}\cP_\text{RW}\left(X,T,\frac{2}{m+1}\right),
        \label{EqPm01}
    \\ \cP_\text{RW}(X,T,r) = e^{-2rT}I_{X}(2rT),
    \label{EqPm0}
\end{gather}
where $I_k(x)$ is the modified Bessel function of the first kind. The approximation \eqref{EqPm01} allows one to obtain the moments \eqref{EqJm} with sufficient accuracy  (the time-dependent exponential prefactor, which absorbs all the finite corrections calculated below, turns out to be irrelevant in the subsequent calculations of Section \ref{SectLDP}).

\begin{figure}
\centering
\begin{minipage}{0.33\textwidth}
    \includegraphics[width=0.5\textwidth]{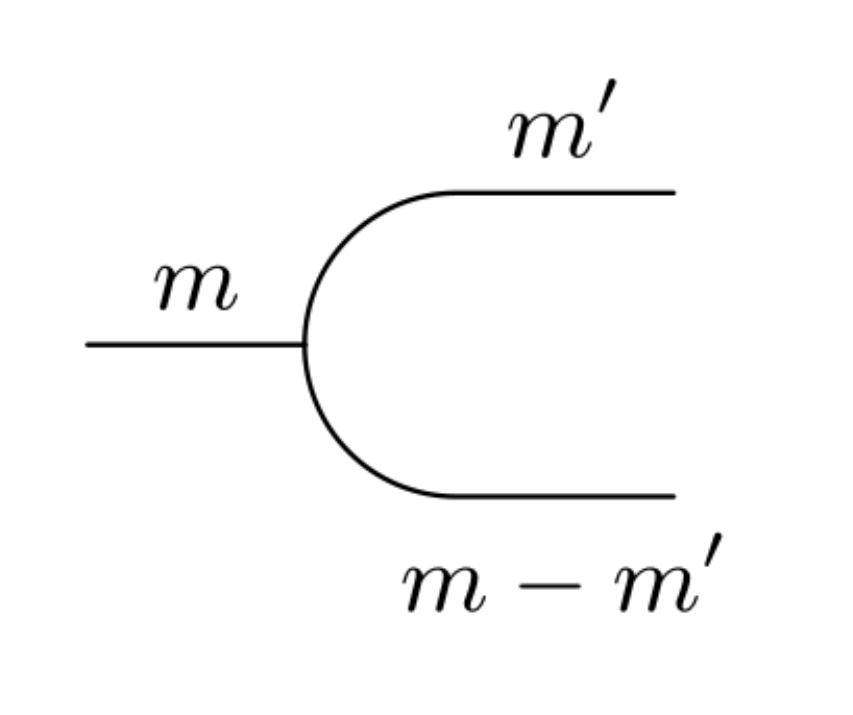}
    \caption{The two-cluster propagation diagram for \(\tilde\cP_m^{(2)}\).
    The line with label $m$ corresponds to the propagation of a cluster of size $m$,
    a junction corresponds to splitting or merging of clusters.\label{Fig2C}}
\end{minipage}
\hfill
\begin{minipage}{0.33\textwidth}
    \includegraphics[width=1.\textwidth]{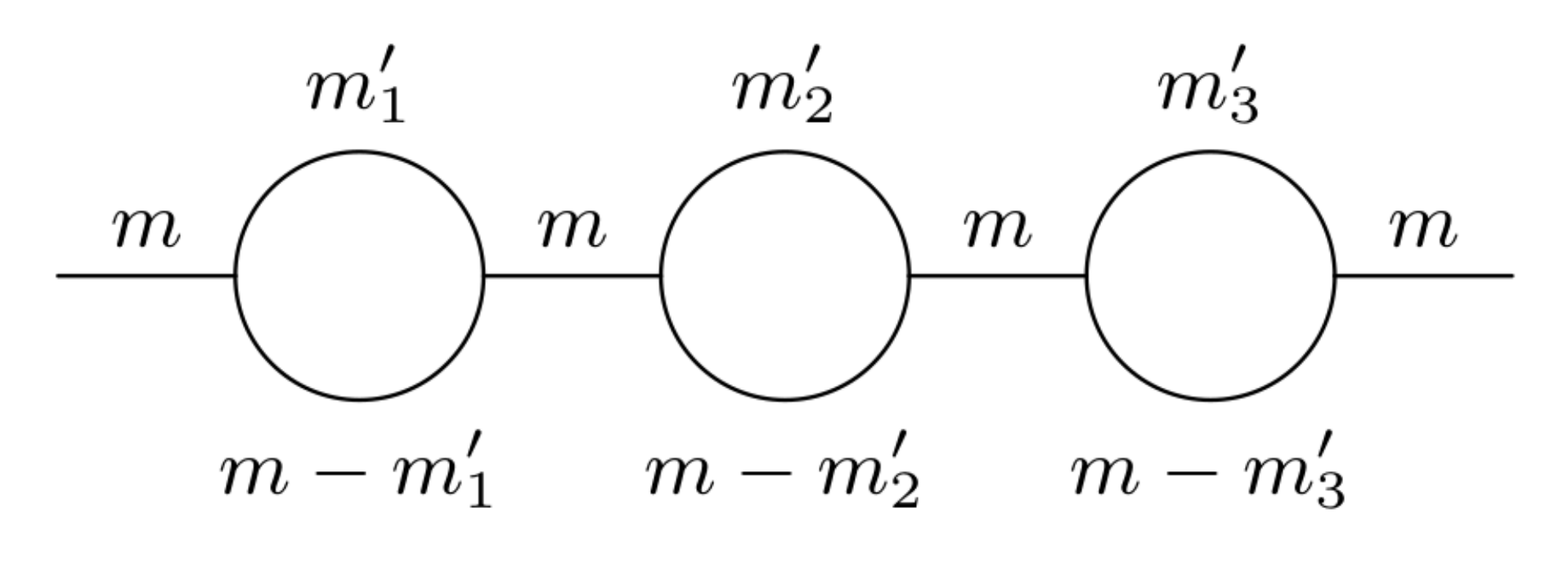}
    \caption{The reducible one-loop diagram for \(\tilde\cP_m^{(1,1\text{-loop},q)}\) with $q=3$.\label{Fig1Lr}}
\end{minipage}
\hfill
\begin{minipage}{0.25\textwidth}
    \includegraphics[width=0.7\textwidth]{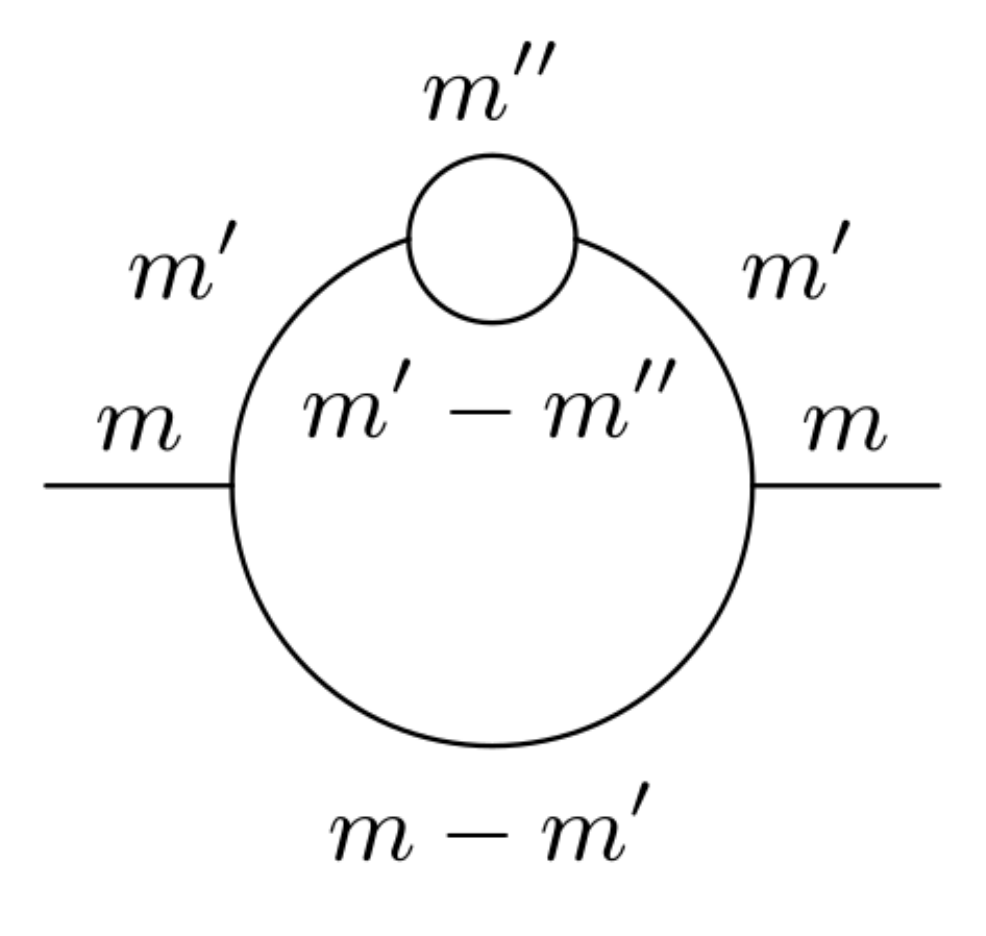}
    \caption{The irreducible two-loop diagram.\label{Fig2L}}
\end{minipage}
\end{figure}

In the rest of this section we show that the result \eqref{EqPm01} is robust in the kinematic regime $X\gg rT$.
To estimate corrections to the one-cluster contribution,
    let us use the asymptotic form of the RW distribution 
\begin{gather}
    \cP_\text{RW}(X,T)
    \simeq e^{-4T}\frac{(2T)^{X}}{X!}.
\end{gather}
The $n$-cluster propagation probability, \(1< n\le m\), 
    which is the probability that $n$ clusters propagate large distances of order of $X$ without coalescing, 
    is suppressed as 
\begin{gather}
    \tilde\cP^{(n)}_m\sim\left(\frac{T n}{X m}\right)^{Xn} \ll \tilde\cP^{(1)}_m,
\end{gather}
so that even the two-cluster contribution, represented in Fig.~\ref{Fig2C}, is insignificant in the extreme transfer regime. 

Now let us consider a split of the cluster of size $m$ into two clusters of sizes $(l, m-l)$, where $l=1,2\ldots m-1$,
    and eventual recombination.
Such short-lived split states, can adjust the one-cluster propagation probability.
The split states are suppressed by the same mechanism as the multi-cluster propagation, 
thus the perturbation theory is justified.  The dual process probability, with dual particle transfers only to the right, containing $q$ consecutive recombinations, 
represented in Fig.~\ref{Fig1Lr}
where all possible split clusters sizes are already summed over, reads
\begin{gather}
    \tilde\cP_m^{(1,1\text{-loop},q)} \approx e^{-\frac{4mT}{m+1}}C_{X+q-1}^q \frac{(m-1)^q}{(X+q)!}\left(\frac{2T}{m+1}\right)^{X+q}.
\end{gather}
Any number of recombinations is acceptable. The full one-loop probability is the sum over trajectories with all possible number of one-loop irreducible insertions,
    which happens to be the tree level probability augmented by an overall factor
\begin{gather}
    \tilde\cP_m^{(1,1\text{-loop})} = \sum_{q=0}^\infty\tilde\cP_m^{(1,1\text{-loop},q)}
        \approx \tilde\cP_m^{(1)}\sum_{q=0}^\infty\frac{X}{X+q}\frac{1}{q!}\left(\frac{m-1}{m+1}2T\right)^q.
\end{gather}

The sum is dominated by several leading terms up to the number \(q\sim rT\ll X\),
    for which \(\frac{X}{X+q}\simeq1\), 
    so the sum can be calculated as follows:
\begin{gather}
    \tilde\cP_m^{(1,1\text{-loop})} \approx \tilde\cP_m^{(1)}\exp\left(\frac{m-1}{m+1}2T\right).
    \label{EqPm1}
\end{gather}
The enhancement from the one-cluster dressing can be interpreted as the onset of thermalization process.
Similarly to the dressing of the instanton with hard modes in the MFT \cite{Saha2026} 
  here the dominant moment is dressed with lower moments' contributions.

An estimate of the next nested cluster splitting contribution suggests 
    that the higher contributions, 
    e.g.~represented in Fig.~\ref{Fig2L},
    are suppressed by powers of the small parameter 
\begin{gather}
    \tilde\cP_m^{(1,l\text{-loop})} \sim \tilde\cP_m^{(1)}X\left(\frac{2T}{X}\right)^l 
        \ll\tilde\cP_m^{(1)},
\end{gather}
where $l\ge2$ is the depth of the recombinations nesting (the number of loops in the corresponding one-particle irreducible diagram).

Thus the one-loop contribution provides a finite (but eventually negligible) enhancement of the dual probability, 
    while higher contributions vanish in the extreme transfer limit $X\gg T$.
Finally, we have shown that the one-loop corrected one-cluster propagation probability \eqref{EqPm1} is a good approximation for the dual process probability. We have
\begin{gather}
    \frac{\braket{\hat J^m}}{W^m} 
        \simeq e^{-2T}I_{X}\left(\frac{4T}{m+1}\right) \label{EqJms}
\end{gather}
The expression for the moments allows one to recover the transferred energy PDF, 
    see Section \ref{SectLDP}.

\end{document}